\documentclass{aa}
\usepackage[T1]{fontenc}
\usepackage{graphicx}
\usepackage{txfonts}
\usepackage{amsmath}
\usepackage{booktabs,tabularx,makecell}
\usepackage{placeins}
\usepackage{flafter}
\usepackage{xcolor}
\usepackage{microtype}
\usepackage{multirow}
\makeatletter
\renewcommand\section{\@startsection{section}{1}{\z@}{-11dd\@plus-2\p@\@minus-2\p@}{5dd}{\large\sffamily\bfseries\boldmath}}
\renewcommand\subsection{\@startsection{subsection}{2}{\z@}{-10dd\@plus-2\p@\@minus-1\p@}{4dd}{\normalsize\sffamily\itshape}}
\makeatother
\usepackage{url}
\usepackage[hidelinks]{hyperref}

\newcommand{\nOrbQual}{1\,132\,901}
\newcommand{\nPairs}{925}

\newcommand{\sMed}{4656}

\newcommand{\dMed}{374}
\newcommand{\nDRthree}{37}

\newcommand{\nDRthreeElig}{34}
\newcommand{\nDRthreeRec}{30}
\newcommand{\pctDRthreeRec}{88}
\newcommand{\nStars}{1849}

\newcommand{\nOrient}{632}
\newcommand{\sameSense}{0.497}
\newcommand{\sameSenseLo}{0.459}
\newcommand{\sameSenseHi}{0.536}

\newcommand{\alignMax}{7}

\newcommand{\nWide}{18\,172}

\newcommand{\fWideChance}{3.3}

\newcommand{\obsAll}{101}
\newcommand{\expAll}{73.8}

\newcommand{\nPmatch}{37}
\newcommand{\nPmatchExp}{35.6}
\newcommand{\nPmatchSd}{5.8}

\newcommand{\nNullPairs}{85\,905}

\newcommand{\ksPdOmega}{0.99}
\newcommand{\chanceAll}{3.0}
\newcommand{\chanceAllSd}{1.9}
\newcommand{\pctChanceAll}{0.32}

\newcommand{\nSampleStars}{1\,987\,953}
\newcommand{\fAllPct}{6.1}

\newcommand{\expNfMem}{73}
\newcommand{\expCells}{73.8}
\newcommand{\corrPpair}{0.15}

\newcommand{\bothInCat}{90}
\newcommand{\mOneMed}{0.86}
\newcommand{\mOneLo}{0.58}
\newcommand{\mOneHi}{1.23}
\newcommand{\nMOne}{202}

\newcommand{\allDmed}{310}

\newcommand{\allSmed}{3457}

\newcommand{\nASBone}{250}
\newcommand{\nASBtwo}{2}

\newcommand{\nPairsASB}{24}

\newcommand{\nEither}{230}
\newcommand{\nNeither}{695}

\newcommand{\pInLo}{183}
\newcommand{\pInMed}{1129}
\newcommand{\pInHi}{3235}

\newcommand{\fMemPctX}{6.32}
\newcommand{\fAllPctX}{6.09}
\newcommand{\nsStars}{14\,516\,128}
\newcommand{\nsFrac}{4.4}
\newcommand{\nsPairs}{124\,184}
\newcommand{\nsUnb}{607\,495}
\newcommand{\nsChance}{2.1}

\newcommand{\ctOpt}{0.94--0.95}
\newcommand{\ctWide}{1.49}

\newcommand{\ctOptFar}{0.95--0.96}

\newcommand{\agPairs}{80\,597}
\newcommand{\agR}{1.34}

\newcommand{\agCl}{436}
\newcommand{\agClStars}{12\,981}
\newcommand{\agClBin}{574}
\newcommand{\agE}{1.00--1.03}
\newcommand{\agEhi}{1.17--1.22}

\newcommand{\thPairs}{66\,602}

\newcommand{\thAll}{1.31--1.32}
\newcommand{\thAllLo}{1.20}
\newcommand{\thAllHi}{1.44}
\newcommand{\thRatio}{1.24--1.27}

\newcommand{\thMh}{1.21--1.23}
\newcommand{\thVt}{1.07--1.08}
\newcommand{\anCl}{888}
\newcommand{\anStars}{39\,137}
\newcommand{\anBin}{1111}
\newcommand{\anE}{1.00--1.11}
\newcommand{\anEhi}{1.09--1.20}
\newcommand{\anTrend}{10}

\newcommand{\gaComp}{1--3}
\newcommand{\gaCompHi}{6}
\newcommand{\gaAge}{1.6 and 4.5}
\newcommand{\gaAgeLo}{1.31}
\newcommand{\gaRage}{0.05--0.23}
\newcommand{\gaVage}{0.13--0.17}
\newcommand{\gaVbright}{0.02}
\newcommand{\seAll}{1.30--1.31}
\newcommand{\seLo}{1.19}

\newcommand{\seLoose}{1.29}
\newcommand{\seLooseLo}{1.18}

\newcommand{\orWide}{1.37 (1.26--1.49)}
\newcommand{\orUnb}{0.96 (0.85--1.09)}
\newcommand{\gbR}{1.31}
\newcommand{\gbLo}{1.21}
\newcommand{\gbHi}{1.42}

\newcommand{\esWide}{1.29--1.31}
\newcommand{\esUnb}{0.97--0.99}

\newcommand{\ctBase}{1.33--1.34}
\newcommand{\ctDrawAll}{1.33}
\newcommand{\ctDrawMh}{1.26--1.27}
\newcommand{\ctBound}{4}

\newcommand{\ctMhCorr}{0.33}
\newcommand{\unbAll}{0.99--1.02}

\newcommand{\preUnb}{0.92--0.93}
\newcommand{\preAll}{1.26}

\newcommand{\thStars}{9\,569\,826}
\newcommand{\thFrac}{4.4}
\newcommand{\thChance}{1.0}
\newcommand{\thLogs}{1.31}
\newcommand{\calDev}{4}
\newcommand{\noColour}{0.02}

\begin{document}

\title{Wide pairs of astrometric binaries in \textit{Gaia} DR4: A catalogue and an excess of 2+2 quadruples}
\titlerunning{Wide pairs of astrometric binaries in \textit{Gaia} DR4}
\author{Md Rashadul Islam}
\authorrunning{M. R. Islam}
\institute{Department of Computer Science and Engineering, Daffodil International University, Dhaka, Bangladesh\\
\email{islam15-6062@s.diu.edu.bd}}
\date{Received ; accepted }

\abstract
{In a 2+2 quadruple, both stars of a wide pair have a close companion. Earlier studies do not agree on whether the two close companions occur independently of each other.
The answer matters for how such systems form.}
{I construct a catalogue of wide pairs of astrometric binaries from \textit{Gaia} DR4 and test whether the binarity of the two stars and the orientations of their inner
orbits are correlated.}
{I used the astrometric orbits of \textit{Gaia} DR4, with periods of about a hundred to a few thousand days. The wide pairs with two such binaries were counted, and this number was compared with the
number expected if the binaries were independent. The expected number was computed with three models of the detection probability, and unbound pairs of stars served as a control. The
test was carried out on a first sample and then repeated on two further samples that have no pair in common with it.}
{I publish a catalogue of \nPairs{} wide pairs in which both stars have a good astrometric orbit; about 0.3\% are chance alignments. Wide pairs
with two astrometric binaries are more common than expected in all three samples and with all three models. The two later samples together (\nsPairs{} and \thPairs{} wide pairs) give a factor
of \thAll{} (95\% intervals within \thAllLo--\thAllHi). The excess is stronger for separations below 5000~au. Unrelated stars that are close on the sky do not show
it. The two inner orbits rotate in the same sense in a fraction \sameSense{} (\sameSenseLo--\sameSenseHi) of \nOrient{} pairs, as expected for random orientations.}
{Close companions occur together in wide pairs about 30\% more often than chance predicts. Close neighbours are not the main cause, and shared composition explains only a small part, but the data cannot separate common formation from a shared age. No common orientation of the inner orbits is found at separations of thousands of au.}


\maketitle
\nolinenumbers\let\linenumbers\nolinenumbers 

\section{Introduction}\label{sec:intro}
In a 2+2 quadruple, two close binaries orbit each other on a wide outer orbit. The two stars of such a wide pair can be thousands of au apart, so
one might expect that a close companion of one star has nothing to do with a close companion of the other. If this is true, the two close companions occur
independently. If they occur together more often than chance predicts, the two stars must share something that matters for having a close companion, such as the way they formed, their
composition or their age. The number of wide pairs with two inner binaries therefore constrains the origin of close binaries.

Earlier studies do not agree on the answer. Spectroscopic binaries were found to be more frequent among distant
tertiary components than among field stars \citep{TokovininSmekhov2002}. In samples of nearby solar-type stars, \citet{Tokovinin2014} and \citet{Riddle2015} found more
2+2 systems than independent companions would give. In contrast, \citet{Halbwachs2017} found no correlation for inner periods
below 10~yr, but their test used 53 wide binaries and expected only 2.3 systems with two inner binaries.
\citet{Tokovinin2023} counted signs of inner binaries in nearly 16\,000 wide pairs within 100~pc and found a small excess, 4.1\% of the pairs
against 3.6\% expected. For very close inner binaries the excess is larger. \citet{Fezenko2022} attributed a factor of about 3 to
a genuine enhancement of eclipsing binaries with periods below 0.4~d, and \citet{Bashi2026} found a factor of
$2.34^{+0.12}_{-0.11}$ from radial-velocity (RV) variability in \textit{Gaia} DR3.

A second question is whether the two inner orbits are aligned. This has been measured mainly for single 2+2 systems with
well-known orbits \citep{Tokovinin2020,Zasche2025}. In triple stars, the inner and outer orbits are aligned when the outer orbit is
smaller than about 50~au, and not aligned beyond 1000~au \citep{Tokovinin2017}. The alignment also depends on mass
\citep{Tokovinin2026}.

\textit{Gaia} DR4 makes it possible to study both questions with one kind of data. It contains astrometric orbits for far more stars than DR3
\citep{Arenou2026}, with periods from about a hundred to a few thousand days. This is mostly the period range in which
\citet{Halbwachs2017} found no correlation. In DR3, \citet{Nagarajan2024} found a few dozen wide pairs in which both stars have
such an orbit. In DR4 there are enough of them for statistics.

In this paper I publish a catalogue of wide pairs in which both stars have an astrometric orbit
(Sects.~\ref{sec:data} and \ref{sec:catalogue}). I then test whether astrometric binaries occur together in wide pairs more often than chance
predicts (Sect.~\ref{sec:population}) and whether the two inner orbits are aligned (Sect.~\ref{sec:orientation}).

\section{Data and pair selection}\label{sec:data}
\subsection{Astrometric orbits}
The orbits come from the table \texttt{nss\_two\_body\_orbit} of \textit{Gaia} DR4 \citep{Arenou2026}. I keep the solution types
\texttt{Orbital}, \texttt{AstroSpectroSB1} and \texttt{AstroSpectroSB2}, which all contain an astrometric orbit. I
require a parallax $\varpi \geq 1$~mas with $\varpi/\sigma_\varpi \geq 10$, and apply the three quality cuts that
\citet{Halbwachs2023} derived for DR3:
\begin{displaymath}
\frac{a}{\sigma_a} > \frac{158}{\sqrt{P}}, \qquad
\frac{\varpi}{\sigma_\varpi} > \frac{20\,000}{P}, \qquad
\sigma_e < 0.079 \ln P - 0.244,
\end{displaymath}
where $a/\sigma_a$ is the significance of the orbit (semi-major axis divided by its uncertainty), $P$ is the period in days and $\sigma_e$ is the uncertainty of the eccentricity. The cuts are applied unchanged; they have not been recalibrated for the longer time span of DR4. The
\nOrbQual{} orbits that pass these cuts are called quality orbits.

\subsection{Wide pairs}
The search covers pairs of quality-orbit stars with an angular separation $\theta \geq 5''$ and a projected separation
$s = \theta/\bar{\varpi} \leq 20\,000$~au, where $\bar{\varpi}$ is the mean parallax of the two stars. The two
parallaxes must agree within 3 times their combined uncertainty, inflated by a factor 1.3, because the listed parallax
uncertainties are too small by about this factor in EDR3 \citep{ElBadry2021} and for the DR3 orbital solutions \citep{Nagarajan2024}. The difference in tangential velocity must not exceed $1.5\,v_\mathrm{esc}$ plus twice its
uncertainty, where $v_\mathrm{esc} = \sqrt{2GM/s}$ with a total mass $M = 4\,M_\odot$ to allow for the inner companions; the factor 1.5 is a margin for the unknown masses and orbital phases.

This gives \nPairs{} pairs with \nStars{} distinct stars (one star belongs to two pairs). Their median projected
separation is \sMed{}~au and their median distance \dMed{}~pc.

\subsection{Checks of the pair sample}\label{sec:checks}
The first and third of these checks were added after the main analysis.

\emph{Chance alignments.} Repeating the search 20 times after displacing the second star of every pair by
$0.2\degr$--$2\degr$ returns $\chanceAll \pm \chanceAllSd$ pairs, so about \pctChanceAll\% of the pairs are chance
alignments.

\emph{Recovery of known pairs.} Of the \nDRthree{} wide pairs with two DR3 orbits listed by \citet{Nagarajan2024},
\nDRthreeElig{} have two DR4 quality orbits, and the search recovers \nDRthreeRec{} of them (\pctDRthreeRec\%); the
missed pairs fall outside the separation limits.

\emph{Scanning artefacts.} A spurious orbit caused by the \textit{Gaia} scanning law could appear in two stars close
on the sky. The two periods of a pair agree within 5\% in \nPmatch{} pairs, compared with $\nPmatchExp \pm
\nPmatchSd$ when periods are shuffled among pairs, and the node difference of the two orbits is consistent with a
uniform distribution (Kolmogorov--Smirnov $p = \ksPdOmega$). There is no sign of shared spurious
solutions.

\section{The catalogue}\label{sec:catalogue}
Table~\ref{tab:sample} shows the first rows of the catalogue; the full table of \nPairs{} pairs is available as a
machine-readable table on Zenodo. For each pair it lists the \textit{Gaia} DR4 identifiers, the
equatorial coordinates (ICRS, epoch J2000.0, propagated from the DR4 reference epoch with the DR4 proper motions),
the $G$ magnitudes and $G_\mathrm{BP}-G_\mathrm{RP}$ colours of both stars, the angular and projected separations, and for both inner orbits the solution type, period, eccentricity, inclination, node, parallax and photocentre semi-major axis with their uncertainties. Component A is the
brighter star in $G$, and the rows are ordered by the right ascension of A.

\begin{figure}[!t]
\centering
\includegraphics[width=\columnwidth]{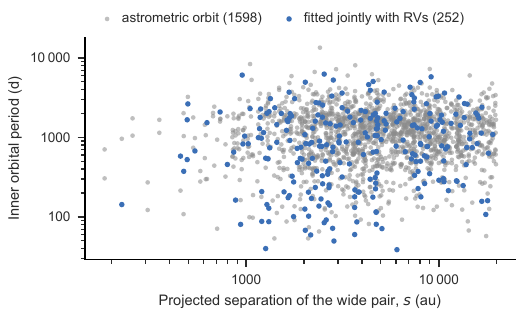}
\caption{Inner orbital period
against projected separation for the \nPairs{} pairs of the catalogue; each pair contributes two points. Blue: orbits
fitted jointly with the \textit{Gaia} RVs; grey: astrometric-only orbits.}
\label{fig:cat}
\end{figure}

Figure~\ref{fig:cat} shows the inner periods against the projected separation. The inner periods have a median of
\pInMed~d, and 90\% lie between \pInLo{} and \pInHi~d. Of the \nStars{} stars,
\nASBone{} have \texttt{AstroSpectroSB1} and \nASBtwo{} \texttt{AstroSpectroSB2} solutions, which were fitted
jointly with the \textit{Gaia} RVs and are therefore also detected spectroscopically; in \nPairsASB{} pairs both
orbits are of this kind. The other orbits are astrometric only. The lack of a joint RV solution is not evidence against
an orbit, because such a fit needs enough RV epochs and a measurable RV amplitude.

Of the \nPairs{} pairs, \nEither{} have an entry in the Washington Double Star Catalog \citep[WDS;][]{Mason2001}
within $5''$ or in the Multiple Star Catalog \citep[MSC;][]{Tokovinin2018} within $10''$ of either star, and
\nNeither{} have neither; the catalogue gives both flags. Because all pairs pass the same physical criteria
(Sect.~\ref{sec:data}), these flags are not used in the analysis.

\begin{table*}[!t]
\caption{First 10 rows of the catalogue of wide pairs of astrometric binaries.}
\label{tab:sample}
\centering
\small
\begin{tabular*}{\textwidth}{@{\extracolsep{\fill}}rccccrrrrll}
\hline\hline\noalign{\vskip 3pt}
Seq & RA$_A$ (J2000) & Dec$_A$ (J2000) & $G_A$ & $G_B$ & $\theta$ ($''$) & $s$ (au) & $P_A$ (d) & $P_B$ (d) & Sol$_A$ & Sol$_B$ \\
\noalign{\vskip 2pt}\hline\noalign{\vskip 3pt}
1 & 00 00 34.23 & $-$32 44 49.7 & 12.73 & 16.16 & 24.6 & 3911 & 1675 & 927 & Orb & Orb \\
\noalign{\vskip 1pt}\specialrule{0.2pt}{0pt}{0pt}\noalign{\vskip 2pt}
2 & 00 00 35.93 & $+$60 06 04.0 & 12.15 & 13.36 & 7.2 & 4374 & 379 & 1452 & Orb & Orb \\
\noalign{\vskip 1pt}\specialrule{0.2pt}{0pt}{0pt}\noalign{\vskip 2pt}
3 & 00 03 25.04 & $-$30 26 06.2 & 11.86 & 12.36 & 51.9 & 12\,449 & 2117 & 1123 & Orb & Orb \\
\noalign{\vskip 1pt}\specialrule{0.2pt}{0pt}{0pt}\noalign{\vskip 2pt}
4 & 00 05 20.37 & $+$16 10 39.1 & 10.58 & 15.26 & 8.8 & 3931 & 1654 & 1318 & ASB1 & Orb \\
\noalign{\vskip 1pt}\specialrule{0.2pt}{0pt}{0pt}\noalign{\vskip 2pt}
5 & 00 08 40.41 & $-$04 50 38.8 & 9.92 & 10.24 & 15.9 & 2729 & 1326 & 2807 & Orb & Orb \\
\noalign{\vskip 1pt}\specialrule{0.2pt}{0pt}{0pt}\noalign{\vskip 2pt}
6 & 00 08 45.56 & $+$38 30 05.4 & 14.48 & 15.30 & 14.4 & 11\,339 & 1125 & 673 & Orb & Orb \\
\noalign{\vskip 1pt}\specialrule{0.2pt}{0pt}{0pt}\noalign{\vskip 2pt}
7 & 00 08 48.50 & $-$47 03 38.8 & 7.73 & 14.36 & 7.2 & 967 & 915 & 1973 & Orb & Orb \\
\noalign{\vskip 1pt}\specialrule{0.2pt}{0pt}{0pt}\noalign{\vskip 2pt}
8 & 00 09 08.38 & $+$49 42 39.4 & 14.76 & 16.48 & 29.1 & 17\,752 & 738 & 1540 & Orb & Orb \\
\noalign{\vskip 1pt}\specialrule{0.2pt}{0pt}{0pt}\noalign{\vskip 2pt}
9 & 00 10 15.92 & $+$39 30 25.4 & 13.62 & 14.14 & 5.0 & 617 & 1066 & 298 & Orb & Orb \\
\noalign{\vskip 1pt}\specialrule{0.2pt}{0pt}{0pt}\noalign{\vskip 2pt}
10 & 00 11 05.28 & $-$56 20 40.1 & 12.07 & 15.72 & 9.7 & 6319 & 246 & 1106 & Orb & Orb \\
\noalign{\vskip 2pt}\hline
\end{tabular*}

\tablefoot{Coordinates are for component A, the brighter star. $\theta$: angular separation; $s$: projected separation; $P_A$, $P_B$: periods of the inner orbits;
Sol: DR4 solution type (Orb: \texttt{Orbital}; ASB1, ASB2: \texttt{AstroSpectroSB1}, \texttt{AstroSpectroSB2}). The full table, with the coordinates of both stars and the other
columns described in Sect.~\ref{sec:catalogue}, is available in machine-readable form.}
\end{table*}

\section{Correlated binarity in wide pairs}\label{sec:population}
If close companions occur independently in the two stars of a wide pair, the number of pairs with two
astrometric binaries can be predicted by multiplying the two probabilities of finding such a binary in each pair and adding
these products over all pairs. The ratio of the observed to this expected number is called $E$. A value of $E = 1$ means that chance is enough to explain
the observed pairs, and $E > 1$ means that binaries occur together more often than that.

\subsection{Samples}\label{sec:sample}
The test needs all wide pairs, also those without binaries. They were therefore selected from the \textit{Gaia} DR4 source table. I used
three samples that have no pair in common and that all require $\varpi/\sigma_\varpi \geq 10$. Sample~1 is limited to $11 < G < 15.5$, $\varpi \geq 2$~mas, declination $> -28\degr$ and
$|b| > 15\degr$; these limits come from an earlier search and were set before this test was planned. Sample~2 covers the rest of the sky with the wider limits $9 \leq G \leq 17$ and
$\varpi \geq 1$~mas, which give a larger number of pairs. Sample~3 combines the sky area of sample~1 with the limits of sample~2 and excludes the pairs in which both stars meet the limits of
sample~1.

The pairs are selected as in Sect.~\ref{sec:data}, with these differences: the separation $s$ is computed with the parallax of the star that has the smaller \textit{Gaia} source identifier, $\theta > 4''$, $1000 \leq s \leq 20\,000$~au, and a velocity
tolerance of $1.5\,v_\mathrm{esc} + 3$~km\,s$^{-1}$, because fainter stars have larger proper-motion errors. Stars that belong to more
than one pair are removed. This gives \nWide{}, \nsPairs{} and \thPairs{} pairs. About \fWideChance\% of the pairs in sample~1, \nsChance\% in sample~2 and \thChance\% in sample~3 are chance
alignments. The stars are mainly F, G, K and early M dwarfs.

\subsection{Expected number of pairs}\label{sec:pgrid}
The probability $p$ that a star has a quality orbit is not the same for all stars. It depends on the brightness, which sets the precision of the
astrometry, and on the absolute magnitude, which follows the mass \citep[see also][]{CastroGinard2024}.

\begin{figure}[!t]
\centering
\includegraphics[width=\columnwidth]{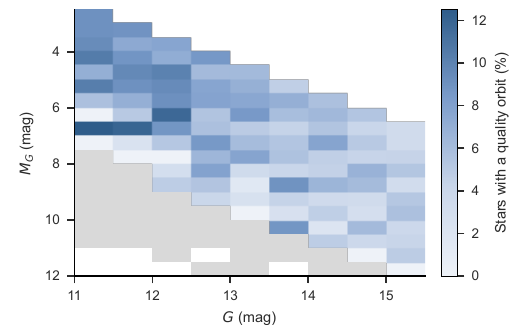}
\caption{Fraction $p$ of wide-pair members with a quality orbit in cells of $G$ and $M_G$; these fractions give the expected
number of pairs with two binaries. Grey: cells with fewer than 20 stars (used, but noisy); white: no stars.}
\label{fig:pgrid}
\end{figure}

I use three models of $p$. The first, called \textit{cells}, takes the fraction of binaries in cells of 0.5~mag in $G$ and $M_G$ (Fig.~\ref{fig:pgrid}). The second, called \textit{logistic},
is a logistic regression on $G$, $M_G$, colour, parallax, ecliptic latitude and number of observations, with squared terms. The third, called \textit{logistic with products}, adds all
products of two of these quantities.

The number of observations is taken as the mean of the 30 nearest stars in the sample that have no quality orbit. The number listed for the star itself is not suitable, because for stars
with an orbit it comes from the orbital fit and is lower than for similar stars, so it would tell the model which stars are binaries (Appendix~\ref{app:calib}).

The two stars of a pair also share things that change $p$, for example their position on the sky. This could give $E > 1$ without any
real link. The test is therefore repeated with unbound pairs. In each wide pair the second star is replaced by a field star within
$1\degr$ that has a similar parallax (within 10\%) and brightness (within 0.5~mag) but moves at more than 10~km\,s$^{-1}$ relative to the
first star. The final measure is $R$, the ratio $E$ of the wide pairs divided by $E$ of the unbound pairs. The models of $p$ are fitted
separately to the two kinds of pairs. The 95\% intervals come from bootstrap resamples of the pairs, with $p$ fitted again each time.

\subsection{Result}\label{sec:excess}
\begin{figure}[!t]
\centering
\includegraphics[width=\columnwidth]{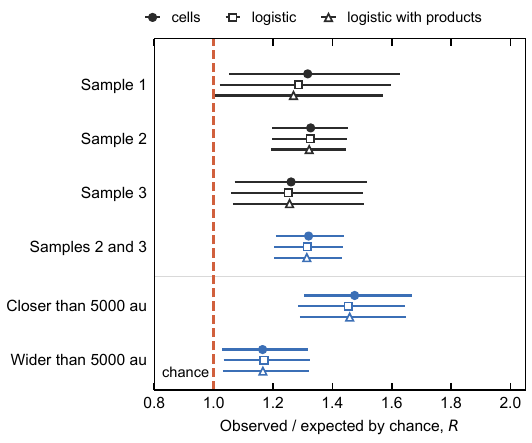}
\caption{Observed number of wide pairs with two astrometric binaries divided by the number expected by chance, relative to the same ratio for unbound pairs ($R$). Symbols: the three models of the
detection probability. Lines: 95\% intervals. Blue: samples~2 and 3 together. The dashed line marks chance. The two lowest groups
divide samples~2 and 3 by the separation of the pair.}
\label{fig:main}
\end{figure}

Wide pairs with two astrometric binaries are more common than chance predicts (Fig.~\ref{fig:main}). In sample~1, \obsAll{} such pairs are observed and
\expAll{} are expected from the cells. Because I added the comparison with unbound pairs only after I had seen this first result, a fair test needed new data, and I therefore repeated it
on sample~2 and later on sample~3. The criterion for these two samples was fixed before the test was run: the excess is regarded as confirmed only if the intervals
of all three models lie above 1.

\begin{table*}[!t]
\caption{Ratio $R$ of the excess in wide pairs to that in unbound pairs, for the three models of $p$.}
\label{tab:main}
\centering
\begin{tabular*}{\textwidth}{@{\extracolsep{\fill}}lrccc}
\hline\hline\noalign{\vskip 3pt}
\multirow{2}{*}{Pairs} & \multirow{2}{*}{Obs.} & \multicolumn{3}{c}{$R$ (95\% interval)} \\
\noalign{\vskip 1pt}\cmidrule{3-5}\noalign{\vskip 1pt}
 & & Cells & Logistic & \multicolumn{1}{c}{Logistic with products} \\
\noalign{\vskip 2pt}\hline\noalign{\vskip 3pt}
\multicolumn{5}{@{}l}{\textit{Single samples}} \\
\noalign{\vskip 2pt}
Sample 1 & 101 & 1.32 (1.05--1.63) & 1.29 (1.02--1.60) & 1.27 (1.00--1.57) \\
\noalign{\vskip 1pt}\specialrule{0.2pt}{0pt}{0pt}\noalign{\vskip 2pt}
Sample 2 & 514 & 1.33 (1.20--1.45) & 1.33 (1.20--1.45) & 1.32 (1.20--1.45) \\
\noalign{\vskip 1pt}\specialrule{0.2pt}{0pt}{0pt}\noalign{\vskip 2pt}
Sample 3 & 217 & 1.26 (1.07--1.52) & 1.25 (1.06--1.50) & 1.26 (1.06--1.51) \\
\noalign{\vskip 1.5pt}\hline\noalign{\vskip 3pt}
\multicolumn{5}{@{}l}{\textit{Samples 2 and 3 combined}} \\
\noalign{\vskip 2pt}
All & 731 & 1.32 (1.21--1.44) & 1.31 (1.21--1.44) & 1.31 (1.20--1.43) \\
\noalign{\vskip 1pt}\specialrule{0.2pt}{0pt}{0pt}\noalign{\vskip 2pt}
$s \geq 5000$~au & 323 & 1.17 (1.03--1.32) & 1.17 (1.03--1.32) & 1.17 (1.03--1.32) \\
\noalign{\vskip 1pt}\specialrule{0.2pt}{0pt}{0pt}\noalign{\vskip 2pt}
$\theta > 10''$ & 344 & 1.21 (1.06--1.37) & 1.20 (1.06--1.36) & 1.20 (1.06--1.36) \\
\noalign{\vskip 1pt}\specialrule{0.2pt}{0pt}{0pt}\noalign{\vskip 2pt}
$R_{<5000}/R_{\geq 5000}$ & $\cdots$ & 1.27 (1.06--1.51) & 1.24 (1.04--1.48) & 1.25 (1.05--1.49) \\
\noalign{\vskip 1pt}\specialrule{0.2pt}{0pt}{0pt}\noalign{\vskip 2pt}
$Z$, colour matched$^{\dagger}$ & 730 & 1.23 (1.12--1.35) & 1.25 (1.14--1.37) & 1.24 (1.13--1.36) \\
\noalign{\vskip 1pt}\specialrule{0.2pt}{0pt}{0pt}\noalign{\vskip 2pt}
$Z$, colour, $v_t$ matched$^{\dagger}$ & 368 & 1.27 (1.12--1.44) & 1.27 (1.12--1.44) & 1.27 (1.12--1.44) \\
\noalign{\vskip 1.5pt}\hline\noalign{\vskip 3pt}
\multicolumn{5}{@{}l}{\textit{Sample 2, $4'' < \theta \leq 10''$}} \\
\noalign{\vskip 2pt}
Wide pairs & 287 & 1.49 (1.31--1.66) & 1.49 (1.31--1.66) & 1.49 (1.31--1.66) \\
\noalign{\vskip 1pt}\specialrule{0.2pt}{0pt}{0pt}\noalign{\vskip 2pt}
Optical pairs & 149 & 0.95 (0.81--1.13) & 0.94 (0.80--1.12) & 0.94 (0.81--1.12) \\
\noalign{\vskip 2pt}\hline
\end{tabular*}

\tablefoot{Obs.: observed number of pairs with two astrometric binaries. $R_{<5000}/R_{\geq 5000}$: ratio of $R$ for pairs closer and wider than 5000~au. $Z$: \textit{Gaia} metallicity;
$v_t$: tangential velocity. The optical pairs are unrelated stars. $^{\dagger}$ Combined after the results of the two samples were known.}
\end{table*}

Both samples meet this criterion, and sample~1 also gives an excess in all three models, although in one of them the interval only just excludes 1 (Table~\ref{tab:main}). Samples~2 and 3 together give
$R$ = \thAll{}, that is, about 30\% more pairs with two binaries than expected. The unbound pairs behave as chance
predicts, with $E$ close to 1 (\unbAll{} in samples~2 and 3), so the excess belongs to the wide pairs and is not produced by the method. The treatment of the number of observations was
fixed after the first evaluation of the samples; Appendix~\ref{app:calib} shows how the result depends on it.

The excess is larger for closer pairs. It is stronger below 5000~au than above, by a factor of \thRatio{}. For pairs wider than 5000~au it is smaller, but the intervals of all three models are still above 1.

\subsection{Possible causes}\label{sec:controls}
Before the excess is taken as a link between the two inner binaries, other causes have to be examined. The following tests and those in Appendices~\ref{app:controls}--\ref{app:galah} were added after the main result was
known and are therefore exploratory, although the criteria of those that lead to a decision were set before each run.

\textit{Light of a close neighbour.} The light of a star that is close on the sky could disturb the astrometry of both stars and create false orbits in both. In that
case, unrelated stars that are close on the sky would show the same excess. At separations of $4''$--$10''$, however, such optical pairs
give $R$ = \ctOpt{}, whereas wide pairs give \ctWide{}, so neighbours are not the main cause.

\textit{Choice of pairs.} The excess remains if only stars far from the Galactic plane are used, if a smaller difference in velocity is required, or if the
unbound partner is taken from a smaller area (Table~\ref{tab:env}).

\textit{Composition.} The two stars of a wide pair have nearly the same composition, and close binaries are more common in metal-poor stars
\citep{Moe2019}, so some excess is expected for this reason alone. The abundances of single stars in GALAH DR4 \citep{Buder2025} show that it is small,
about \gaComp\% (upper limit \gaCompHi\%; Appendix~\ref{app:galah}). The excess also remains when the unbound partner has a similar \textit{Gaia}
metallicity and colour (Table~\ref{tab:main}).

\textit{Age.} The two stars also have the same age, and if the fraction of binaries that \textit{Gaia} detects changes with age, this alone would produce an excess. The tests with tangential
velocities and with stars in open clusters are not precise enough to decide whether this happens. Ages from GALAH allow an effect large enough to explain the whole excess, but
these ages are probably disturbed by the light of the companions themselves (Appendix~\ref{app:galah}). A shared age therefore remains a possible cause of part or all of the excess.

\section{Relative orientation of the inner orbits}\label{sec:orientation}
If the two inner binaries formed from gas that rotated in the same direction, their orbits could still have similar orientations today. An astrometric orbit gives the inclination $i$ between
$0\degr$ and $180\degr$, and this shows in which sense the star moves on the sky. The node, however, is known only up to
$180\degr$, so the angle between the two orbits cannot be measured without ambiguity. I therefore use a simpler number that does not need the node: the fraction
$C$ of pairs whose two inner orbits rotate in the same sense (both $i < 90\degr$ or both $i > 90\degr$).

For random orientations $C = 0.5$, and if a fraction $f$ of the systems have closely aligned orbits and the rest are random, $C = 0.5 + f/2$.
Orbits with $|i - 90\degr| < 10\degr$ are left out, because their sense is uncertain, and $C$ is compared with 10\,000 random pairings of the same stars.

For the \nOrient{} catalogue pairs that remain, $C = \sameSense$ (\sameSenseLo--\sameSenseHi), the same value as for the random pairings. The orbits thus show
no sign of alignment, and at most about \alignMax\% of the systems can have closely aligned inner orbits (95\% upper limit). A weaker,
partial alignment is not excluded, because it would change $C$ only slightly.

\section{Discussion and conclusions}\label{sec:discussion}
\subsection{Two binaries in one wide pair}
The binarity of the two stars of a wide pair is correlated: astrometric binaries occur in both stars about 30\% more often than expected for independent companions. This excess is found in three separate samples and with three
models of the detection probability, but not in unbound pairs of similar stars.

Earlier studies disagreed on this point. \citet{Halbwachs2017} concluded that inner binaries with periods below 10~yr occur independently in the two stars. They observed
2 systems with two inner binaries and expected 2.3. With an excess of 30\% they would have expected 3, a difference that such a small sample cannot show. Their count is thus
compatible with the result found here, although their conclusion is different. The excess found here has the same sign as those of \citet{Tokovinin2014}, \citet{Riddle2015} and
\citet{Tokovinin2023}. The last of these is closest to the present test in size, and its numbers correspond to a ratio of about 1.15. It counts all signs of
binarity together and does not correct for the brightness of the stars, so the two values cannot be compared directly.

The excess seems to be larger for closer inner binaries, with a factor of about 3 for eclipsing binaries \citep{Fezenko2022} and 2.3 for binaries found from
RV variability \citep{Bashi2026}. These studies use other methods and other selections, so the trend with period has to be tested with one method before it can be interpreted.
\citet{Bashi2026} also found that the excess becomes weaker for wider pairs, in agreement with the present result.

The physical origin of the excess remains unclear, because the data cannot separate a common formation of the two inner binaries from a shared age. In the first case, a core
first splits into two wide stars, and the disc around each star then splits again \citep{TokovininMoe2020}. If the two discs are fed by the same gas, conditions that favour a companion in one of them
would also favour a companion in the other. In the second case, there is no direct link between the two inner binaries, but the fraction of detectable binaries changes with age, and the two
stars, having the same age, are affected in the same way. These two explanations could be separated with reliable ages for both stars of many wide pairs, for example from stars whose age is not
disturbed by the light of a companion.

The decrease of the excess with separation may have a similar explanation. Some very wide pairs probably form later, when stars that were not born together become bound while their cluster
dissolves \citep{Kouwenhoven2010}. No link between the inner binaries is expected in such pairs, and if they are more common at large separations, they would weaken the excess
there. I have not tested this idea.

\subsection{Orientation}
The two inner orbits do not prefer the same sense of rotation. This agrees with what is known for triple stars, in which outer orbits wider than 1000~au are not aligned with the
inner orbits \citep{Tokovinin2017}, because most of the pairs studied here are between 1000 and 20\,000~au apart. \citet{Tokovinin2026} argued that the dynamics of the stars dominates at large distances, and
accretion of gas only within about 100~au. If aligned inner orbits exist, they should therefore be looked for in tighter 2+2 systems, which the catalogue hardly contains.

\subsection{Limitations}
The result depends on the model of the detection probability. The three models agree, but they could share an error that is not visible here, and the unbound pairs are the main
protection against this. Astrometric orbits also miss inner binaries in which the two stars have equal mass and brightness, because the centre of light then does not move, so the result does not
describe such binaries. False orbits that occur independently in the two stars would make the measured excess smaller, not larger.

\subsection{Conclusions}
\begin{enumerate}
\setlength{\itemsep}{2pt}
\item I publish a catalogue of \nPairs{} wide pairs in which both stars have a good astrometric orbit in \textit{Gaia} DR4. About 0.3\% are chance
alignments.
\item Astrometric binaries occur in both stars of a wide pair about 30\% more often than chance predicts ($R$ = \thAll{}, 95\% intervals within
\thAllLo--\thAllHi). The excess is stronger below 5000~au.
\item Close neighbours are not the main cause, and shared composition explains only a small part. Common formation and a shared age both remain possible.
\item The two inner orbits show no common orientation. At most about \alignMax\% of the systems can have closely aligned inner orbits.
\end{enumerate}

The catalogue, the table of detection probabilities and the analysis code are available on Zenodo
(\url{https://doi.org/10.5281/zenodo.25563402}).

\begin{acknowledgements}
This work has made use of data from the European Space Agency (ESA) mission \textit{Gaia}
(\url{https://www.cosmos.esa.int/gaia}), processed by the \textit{Gaia} Data Processing and Analysis Consortium
(DPAC). This work made use of the Fourth Data Release of the GALAH Survey \citep{Buder2025}, provided by AAO Data Central (datacentral.org.au). This research has made use of the SIMBAD database and the VizieR catalogue access tool, operated at CDS,
Strasbourg, France. The author used the generative AI assistant Claude (Anthropic) to write and run the analysis
code, to search and check the literature, and to draft and edit the text, and Gemini (Google) for a critical review of the statistical method, which suggested the bias from the number of observations discussed in Appendix~\ref{app:calib}. The author directed the revision of the text, compared seven catalogue pairs (14 stars) with the \textit{Gaia} archive, recomputed the ratios $R$ of the three samples in Table~\ref{tab:main} from the tables on Zenodo, checked the values quoted from four of the cited papers, and takes full responsibility for the content.
\end{acknowledgements}

\FloatBarrier
\makeatletter\renewcommand\@openbib@code{\setlength{\itemsep}{3.5pt}}\makeatother
\bibliographystyle{aa}
\bibliography{refs}

\begin{appendix}
\section{First sample in detail}\label{app:first}
\subsection{Detection probability and expected number}
The pairs of sample~1 have a median distance of \allDmed~pc and a median projected separation of \allSmed~au. Of the
\nSampleStars{} stars in its limits, \fAllPct\% have a quality orbit. The probability $p$ falls from about 8\% for $M_G = 2$--4 to about
4\% for $M_G > 10$ (Table~\ref{tab:pmg}). The full grid is available with the catalogue. The light of an unresolved companion makes a binary
brighter in $M_G$, so the cells contain some information on binarity itself. This should make a real excess smaller, not
create one.

A simple estimate of the expected number is $N \bar{p}^{\,2}$, the number of pairs times the square of the mean probability. It gives \expNfMem{}
with the binary fraction of the pair members (\fMemPctX\%) and 67.4 with that of all stars (\fAllPctX\%; 67.6 with the rounded value of 6.1\%). The value from the cells, \expCells{}, is
slightly larger, because the probabilities of the two stars of a pair are similar (correlation coefficient \corrPpair).

\subsection{Observed pairs and variants of the test}
Of the \obsAll{} observed pairs, \bothInCat{} are also in the catalogue; the two selections differ slightly in their separation and
velocity limits. The primaries of the \nMOne{} inner binaries have a median mass of \mOneMed~$M_\odot$, and 90\% lie between
\mOneLo{} and \mOneHi~$M_\odot$, according to the DR4 \texttt{nss\_masses} table. Table~\ref{tab:excess} gives variants of the test with cells. $E$ lies between 1.24 and
1.48, and the interval includes 1 in two of them, both with fewer observed pairs. Table~\ref{tab:models} compares wide pairs with
\nNullPairs{} unbound pairs (five draws per wide pair; about 5\% of the draws found no suitable star).

\begin{table}[!t]
\caption{Detection probability $p$ of a quality orbit by absolute magnitude, for the members of the \nWide{} wide pairs of sample~1.}
\label{tab:pmg}
\centering
\footnotesize
\begin{tabular*}{0.7\columnwidth}{@{\extracolsep{\fill}}lrr}
\hline\hline\noalign{\vskip 3pt}
$M_G$ (mag) & Stars & $p$ (\%) \\
\noalign{\vskip 2pt}\hline\noalign{\vskip 3pt}
2--4 & 2994 & 8.4 \\
\noalign{\vskip 1pt}\specialrule{0.2pt}{0pt}{0pt}\noalign{\vskip 2pt}
4--6 & 13\,386 & 7.6 \\
\noalign{\vskip 1pt}\specialrule{0.2pt}{0pt}{0pt}\noalign{\vskip 2pt}
6--8 & 14\,600 & 5.3 \\
\noalign{\vskip 1pt}\specialrule{0.2pt}{0pt}{0pt}\noalign{\vskip 2pt}
8--10 & 4692 & 4.8 \\
\noalign{\vskip 1pt}\specialrule{0.2pt}{0pt}{0pt}\noalign{\vskip 2pt}
10--12 & 655 & 3.7 \\
\noalign{\vskip 1.5pt}\hline\noalign{\vskip 3pt}
All & 36\,344 & 6.3 \\
\noalign{\vskip 2pt}\hline
\end{tabular*}

\tablefoot{The last row includes 17 stars with $M_G > 12$, none of which has a quality orbit.}
\end{table}

\begin{table}[!t]
\caption{Ratio $E$ of observed to expected wide pairs with two astrometric binaries in sample~1, for variants of the test with cells.}
\label{tab:excess}
\centering
\footnotesize
\setlength{\tabcolsep}{2pt}\begin{tabular*}{\columnwidth}{@{\extracolsep{\fill}}lrrrl}
\hline\hline\noalign{\vskip 3pt}
Sample or model & Pairs & Obs. & Exp. & $E$ (95\% interval) \\
\noalign{\vskip 2pt}\hline\noalign{\vskip 3pt}
Main estimate, all pairs & 18\,172 & 101 & 73.8 & 1.37 (1.13--1.62) \\
\noalign{\vskip 1pt}\specialrule{0.2pt}{0pt}{0pt}\noalign{\vskip 2pt}
$s = 1000$--$5000$~au & 11\,721 & 72 & 52.6 & 1.37 (1.09--1.64) \\
\noalign{\vskip 1pt}\specialrule{0.2pt}{0pt}{0pt}\noalign{\vskip 2pt}
$s = 5000$--$20\,000$~au & 6451 & 29 & 21.7 & 1.34 (0.88--1.80) \\
\noalign{\vskip 1pt}\specialrule{0.2pt}{0pt}{0pt}\noalign{\vskip 2pt}
$\theta > 10''$ & 10\,744 & 57 & 38.5 & 1.48 (1.13--1.84) \\
\noalign{\vskip 1pt}\specialrule{0.2pt}{0pt}{0pt}\noalign{\vskip 2pt}
$p$ from all sample stars & 18\,172 & 101 & 71.5 & 1.41 (1.15--1.69) \\
\noalign{\vskip 1pt}\specialrule{0.2pt}{0pt}{0pt}\noalign{\vskip 2pt}
Cells also split by metallicity & 18\,172 & 101 & 75.4 & 1.34 (1.11--1.58) \\
\noalign{\vskip 1.5pt}\hline\noalign{\vskip 3pt}
Main-sequence pairs only$^{\dagger}$ & 16\,899 & 99 & 71.2 & 1.39 (1.14--1.63) \\
\noalign{\vskip 1pt}\specialrule{0.2pt}{0pt}{0pt}\noalign{\vskip 2pt}
Spurious-signal flags out$^{\dagger}$ & 18\,172 & 86 & 67.9 & 1.27 (1.03--1.52) \\
\noalign{\vskip 1pt}\specialrule{0.2pt}{0pt}{0pt}\noalign{\vskip 2pt}
Same, constrained periods$^{\dagger}$ & 18\,172 & 54 & 43.5 & 1.24 (0.93--1.57) \\
\noalign{\vskip 2pt}\hline
\end{tabular*}

\tablefoot{Obs., Exp.: observed and expected numbers of such pairs. Intervals: 2000 bootstrap resamples of the pairs. The probability $p$ is estimated separately for each subset, so the expected numbers of the two separation ranges do not add up to that of all pairs. Spurious-signal flags out: orbits are not counted as binaries if \texttt{astro\_scanangle\_sig35} is above 10.44, or if the absolute value of \texttt{astro\_circ\_scanangle\_freq\_offset} divided by \texttt{astro\_circ\_freq} is above 0.269; these limits are the 99th percentiles of the \texttt{AstroSpectroSB1} orbits \citep[for these diagnostics see][]{Arenou2026,Sahlmann2026}. Constrained periods: in addition, only orbits with $P < 2000$~d and $\sigma_P/P < 0.2$ are counted. $^{\dagger}$~Exploratory (Sect.~\ref{sec:controls}).}
\end{table}

\begin{table}[!t]
\caption{Wide pairs of sample~1 compared with unbound pairs, for the three models of $p$.}
\label{tab:models}
\centering
\footnotesize
\setlength{\tabcolsep}{2pt}\begin{tabular*}{\columnwidth}{@{\extracolsep{\fill}}lccc}
\hline\hline\noalign{\vskip 3pt}
Model & $E$, wide & $E$, unbound & $R$ \\
\noalign{\vskip 2pt}\hline\noalign{\vskip 3pt}
Cells & 1.37 (1.12--1.61) & 1.04 (0.90--1.18) & 1.32 (1.05--1.63) \\
\noalign{\vskip 1pt}\specialrule{0.2pt}{0pt}{0pt}\noalign{\vskip 2pt}
Logistic & 1.30 (1.07--1.53) & 1.01 (0.87--1.14) & 1.29 (1.02--1.60) \\
\noalign{\vskip 1pt}\specialrule{0.2pt}{0pt}{0pt}\noalign{\vskip 2pt}
With products & 1.28 (1.05--1.50) & 1.01 (0.87--1.14) & 1.27 (1.00--1.57) \\
\noalign{\vskip 2pt}\hline
\end{tabular*}

\tablefoot{$E$: ratio of observed to expected pairs with two astrometric binaries; $R$: ratio of the two $E$ values. Intervals (95\%): 1000 bootstrap resamples of the wide pairs, with $p$ refitted each time.}
\end{table}

\section{Second and third samples and control tests}\label{app:controls}
\subsection{Samples}
Sample~2 has \nsStars{} stars, of which \nsFrac\% have a quality orbit, and was compared with \nsUnb{} unbound pairs.
Table~\ref{tab:newsky} gives all subsets. With 20 new sets of random unbound partners the mean is $R$ = \ctDrawAll{}, so the result does not depend on
the draw. Table~\ref{tab:third} gives the tests with matched partners on sample~3, which has \thStars{} stars, of which \thFrac\% have a quality orbit; these tests use 20 sets of draws. For pairs wider than $10''$ the intervals of sample~2 alone just include 1 (Table~\ref{tab:newsky}), but those of samples~2 and 3 together do not (Table~\ref{tab:main}).

\begin{table*}[!t]
\caption{Sample~2: subsets of the wide pairs and control tests.}
\label{tab:newsky}
\label{tab:controls}
\centering
\footnotesize
\setlength{\tabcolsep}{1.6pt}\begin{tabular*}{\textwidth}{@{\extracolsep{\fill}}lrrccc@{\hskip 5pt}c@{\hskip 5pt}ccc@{\hskip 5pt}c@{\hskip 5pt}ccc}
\hline\hline\noalign{\vskip 3pt}
\multirow{2}{*}{Pairs} & \multirow{2}{*}{Number} & \multirow{2}{*}{Obs.} & \multicolumn{3}{c}{Cells} & & \multicolumn{3}{c}{Logistic} & & \multicolumn{3}{c}{Logistic with products} \\
\noalign{\vskip 1pt}\cmidrule{4-6}\cmidrule{8-10}\cmidrule{12-14}\noalign{\vskip 1pt}
 & & & $E$ & $E_\mathrm{unb}$ & $R$ (95\% interval) & & $E$ & $E_\mathrm{unb}$ & $R$ (95\% interval) & & $E$ & $E_\mathrm{unb}$ & $R$ (95\% interval) \\
\noalign{\vskip 2pt}\hline\noalign{\vskip 3pt}
\multicolumn{14}{@{}l}{\textit{Subsets of the wide pairs}} \\
\noalign{\vskip 2pt}
All pairs & 124\,184 & 514 & 1.36 & 1.02 & 1.33 (1.20--1.45) &  & 1.33 & 1.01 & 1.33 (1.20--1.45) &  & 1.32 & 1.00 & 1.32 (1.20--1.45) \\
\noalign{\vskip 1pt}\specialrule{0.2pt}{0pt}{0pt}\noalign{\vskip 2pt}
$s < 5000$~au & 59\,627 & 291 & 1.50 & 0.99 & 1.51 (1.29--1.70) &  & 1.46 & 0.98 & 1.49 (1.28--1.68) &  & 1.45 & 0.97 & 1.49 (1.28--1.68) \\
\noalign{\vskip 1pt}\specialrule{0.2pt}{0pt}{0pt}\noalign{\vskip 2pt}
$s \geq 5000$~au & 64\,557 & 223 & 1.21 & 1.05 & 1.15 (1.00--1.31) &  & 1.19 & 1.03 & 1.15 (1.01--1.32) &  & 1.18 & 1.03 & 1.15 (1.01--1.31) \\
\noalign{\vskip 1pt}\specialrule{0.2pt}{0pt}{0pt}\noalign{\vskip 2pt}
$\varpi \geq 2$~mas & 54\,215 & 243 & 1.27 & 0.95 & 1.33 (1.17--1.54) &  & 1.23 & 0.94 & 1.31 (1.15--1.53) &  & 1.23 & 0.93 & 1.32 (1.15--1.52) \\
\noalign{\vskip 1pt}\specialrule{0.2pt}{0pt}{0pt}\noalign{\vskip 2pt}
$|b| > 5\degr$ & 88\,813 & 368 & 1.37 & 1.02 & 1.34 (1.19--1.49) &  & 1.34 & 1.01 & 1.33 (1.18--1.48) &  & 1.33 & 1.00 & 1.33 (1.18--1.48) \\
\noalign{\vskip 1pt}\specialrule{0.2pt}{0pt}{0pt}\noalign{\vskip 2pt}
$\theta > 10''$$^{\dagger}$ & 61\,577 & 227 & 1.20 & 1.03 & 1.17 (0.99--1.32) &  & 1.18 & 1.01 & 1.16 (0.99--1.31) &  & 1.17 & 1.01 & 1.16 (0.99--1.31) \\
\noalign{\vskip 1.5pt}\hline\noalign{\vskip 3pt}
\multicolumn{14}{@{}l}{\textit{Control tests}} \\
\noalign{\vskip 2pt}
Wide, $4'' < \theta \leq 10''$ & 62\,607 & 287 & 1.51 & 1.02 & 1.49 (1.31--1.66) &  & 1.49 & 1.00 & 1.49 (1.31--1.66) &  & 1.48 & 0.99 & 1.49 (1.31--1.66) \\
\noalign{\vskip 1pt}\specialrule{0.2pt}{0pt}{0pt}\noalign{\vskip 2pt}
Optical, $4'' < \theta \leq 10''$ & 68\,949 & 149 & 0.93 & 0.98 & 0.95 (0.81--1.13) &  & 0.91 & 0.96 & 0.94 (0.80--1.12) &  & 0.90 & 0.96 & 0.94 (0.81--1.12) \\
\noalign{\vskip 1pt}\specialrule{0.2pt}{0pt}{0pt}\noalign{\vskip 2pt}
$Z$, colour matched & 122\,444 & 513 & 1.34 & 1.08 & 1.24 (1.12--1.39) &  & 1.33 & 1.06 & 1.25 (1.13--1.41) &  & 1.32 & 1.05 & 1.25 (1.13--1.40) \\
\noalign{\vskip 1pt}\specialrule{0.2pt}{0pt}{0pt}\noalign{\vskip 2pt}
Same, $s < 5000$~au & 58\,929 & 290 & 1.47 & 1.05 & 1.40 (1.19--1.59) &  & 1.47 & 1.04 & 1.41 (1.21--1.62) &  & 1.45 & 1.03 & 1.41 (1.20--1.61) \\
\noalign{\vskip 2pt}\hline
\end{tabular*}

\tablefoot{Number: number of pairs; Obs.: observed number of pairs with two astrometric binaries; $E$, $E_\mathrm{unb}$: ratio of the observed to the expected number, for the pairs of the row and for unbound pairs; $R = E/E_\mathrm{unb}$ with its 95\% interval from 1000 (all pairs), 300 (other subsets) or 200 to 500 (control tests) bootstrap resamples. The criterion of Sect.~\ref{sec:excess} refers to the first row only. In the rows with matched metallicity $Z$ and colour, the unbound partners also match in these two quantities; the values use one set of five draws per pair, and the text gives the means of 20 sets. $^{\dagger}$~Exploratory (Sect.~\ref{sec:controls}).}
\end{table*}

\begin{table}[!t]
\caption{Further tests of $R$, with 95\% intervals.}
\label{tab:third}
\label{tab:env}
\centering
\footnotesize
\setlength{\tabcolsep}{1pt}\begin{tabular*}{\columnwidth}{@{\extracolsep{\fill}}lccc}
\hline\hline\noalign{\vskip 3pt}
Pairs & Cells & Logistic & With products \\
\noalign{\vskip 2pt}\hline\noalign{\vskip 3pt}
\multicolumn{4}{@{}l}{\textit{Sample 3}} \\
\noalign{\vskip 2pt}
$Z$, colour matched & 1.21 (1.03--1.45) & 1.23 (1.04--1.48) & 1.22 (1.03--1.47) \\
\noalign{\vskip 1pt}\specialrule{0.2pt}{0pt}{0pt}\noalign{\vskip 2pt}
also $v_t$ matched & 1.08 (0.84--1.38) & 1.08 (0.84--1.39) & 1.07 (0.83--1.38) \\
\noalign{\vskip 1.5pt}\hline\noalign{\vskip 3pt}
\multicolumn{4}{@{}l}{\textit{Samples 2 and 3 combined}} \\
\noalign{\vskip 2pt}
$|b| > 30\degr$ & 1.41 (1.20--1.66) & 1.39 (1.18--1.64) & 1.39 (1.18--1.64) \\
\noalign{\vskip 1pt}\specialrule{0.2pt}{0pt}{0pt}\noalign{\vskip 2pt}
Lower velocity & 1.33 (1.22--1.46) & 1.32 (1.21--1.45) & 1.32 (1.21--1.45) \\
\noalign{\vskip 1pt}\specialrule{0.2pt}{0pt}{0pt}\noalign{\vskip 2pt}
Near partners & 1.28 (1.15--1.43) & 1.28 (1.15--1.43) & 1.29 (1.15--1.44) \\
\noalign{\vskip 2pt}\hline
\end{tabular*}

\tablefoot{$Z$: \textit{Gaia} metallicity; $v_t$: tangential velocity. The values of sample~3 are means of 20 sets of unbound draws. The last three rows, explained in Appendix~\ref{app:dust}, use only stars far from the Galactic plane, a lower velocity tolerance ($1.5\,v_\mathrm{esc} + 1$~km\,s$^{-1}$) and unbound partners from within $0.25\degr$.}
\end{table}

\subsection{Pair selection}
The motion of an inner binary could disturb the parallax and proper motion of a star, and the pair could then be lost. This would bias
$R$. For about 98\% of the binaries the source table already lists the values of the orbital solution. For the other 2\% the values were replaced
by those of the orbital solution, and the pairs were selected again. This gives $R$ = \seAll{} for samples~2 and 3 together (lowest limit \seLo). With
looser cuts and the original values, $R$ = \seLoose{} (lowest limit \seLooseLo). The selection does not create the excess.

\subsection{Dust, velocity and partner distance}\label{app:dust}
The lower part of Table~\ref{tab:env} gives three further checks. Dust near the Galactic plane could make $p$ similar for
neighbouring stars, so only stars with $|b| > 30\degr$ were used. Some wide pairs could be unbound stars that move together, so the velocity
tolerance was lowered to $1.5\,v_\mathrm{esc} + 1$~km\,s$^{-1}$. The conditions of the observations could change within $1\degr$, so the unbound partners were taken from within
$0.25\degr$. The excess remains in all three.

\subsection{Optical pairs}
Optical pairs have parallaxes that differ by more than $5\sigma$ and motions that differ by more than 10~km\,s$^{-1}$. The
difference between wide and optical pairs at $4''$--$10''$ is significant in all three models (Table~\ref{tab:controls}). At
$10''$--$20''$ the optical pairs show no excess either (\ctOptFar{}).

\subsection{Metallicity}
Partners match within 0.15~dex and, in colour, within 0.15~mag, and metallicity is added to the models of $p$.
In sample~2, averaged over 20 sets of draws, this lowers $R$ from \ctBase{} to \ctDrawMh{}. In sample~3 it gives \thMh{}. The metallicities are
noisy (their correlation within wide pairs is only \ctMhCorr{}), so the matching is incomplete. A rough estimate that corrects for this noise gives an excess of about
\ctBound\% from metallicity alone.

\subsection{Velocity as an indicator of age}
Older stars move faster on average. The tangential velocity relative to the local mean motion was matched within 0.15~dex. In sample~2,
\agPairs{} pairs have such a partner, and $R$ = \agR{}. In sample~3, $R$ = \thVt{}, which is not significant.

\subsection{Open clusters}
Stars of the same open cluster share age and composition but are mostly not bound to each other. I counted same-cluster pairs in which both stars are binaries,
for members listed by \citet{Hunt2023}. Astrometric binaries are rarer among these members than in the field, possibly because of how members are selected, so
$p$ was scaled by one constant. The upper limit of observed over expected pairs was required to be below 1.19 in all three models, a limit
below the excess of the matched pairs in sample~2 (Table~\ref{tab:controls}). For \agCl{} clusters (\agClStars{} stars, \agClBin{} binaries) the ratio is \agE{}
with upper limits of \agEhi{}. For \anStars{} other stars in \anCl{} clusters (\anBin{} binaries) it is \anE{} with upper limits of
\anEhi{}. Both tests miss the requirement with the cells and are therefore
undecided. In the second set $p$ rises with cluster age in the logistic models. For a constant star-formation rate over
10~Gyr this trend would give an excess of up to \anTrend\%. Few clusters are older than 1~Gyr, so older ages rest on
extrapolation.

\section{Calibration and sensitivity of the detection probability}\label{app:calib}
\subsection{Number of observations}
The number of good observations of a star is a natural covariate, because more observations make an orbit easier to detect. In DR4,
however, this number comes from the orbital fit for stars that have an orbit, and it is then lower than for similar stars without one (at $G = 10$ about 544 against 720). A
model that uses it can partly recognise the binaries, and the expected number of pairs becomes too large. I therefore use the mean number of the 30 nearest stars in the sample that
have no quality orbit, which describes how often \textit{Gaia} observed that part of the sky but does not depend on the binarity of the star.

The choice can be tested with the unbound pairs, for which $E$ should be 1. With the star's own number the logistic models give $E$ = \preUnb{} for the unbound pairs of sample~2, and
with the local number $E$ is \unbAll{} in samples~2 and 3. The effect on $R$ is smaller, because it is partly cancelled in the ratio: $R$ of the logistic models is \preAll{} with the
star's own number and \thLogs{} with the local number for the two samples together. The cells do not use this covariate. The local number was introduced after the first evaluation of the
three samples, and the criterion of Sect.~\ref{sec:excess} was left unchanged.

\subsection{Test of the probabilities}
If one star is a binary and only the predicted $p$ of the other is used, the sum should agree with the sum of $p_1 p_2$. It does so within
\calDev\% in all models. When $E$ is corrected with the remaining differences, wide pairs give \esWide{} and unbound pairs \esUnb{}.

\subsection{Flexible model}
Gradient boosting with the same six covariates, cross-fitted in five folds, gives $R$ = \gbR{} (\gbLo--\gbHi) for samples~2 and 3 together, in agreement with the
three models of the main text. Leaving out the colour, which together with $M_G$ could reveal an unresolved companion, changes $R$ of the logistic models by at most \noColour.

\subsection{Odds ratio}
As an independent method that needs no expected number, I fitted a logistic regression of the binarity of one star on that of the other, with the covariates of
both stars. The odds ratio is \orWide{} for wide pairs and \orUnb{} for unbound pairs, where 1 is expected.

\newpage
\section{Shared composition and age from single stars}\label{app:galah}
\subsection{Method}
Suppose that the binarity of the two stars is independent at given brightness, colour, composition and age. Sharing the last two then still gives an excess
of $1 + \mathrm{Var}(f)$, where $f$ is the factor by which composition and age change $p$, with a mean of 1. This can be measured with single stars. I
used 284\,237 dwarfs ($M_G > 3$) with GALAH DR4 parameters in samples~2 and 3, of which 22\,177 have a quality orbit. Fits to two random halves
of the stars remove the fitting noise, and the correlation of $f$ in 107 wide pairs with both stars in GALAH corrects for measurement errors. Simulated
data with a known effect were recovered.

\subsection{Result}
[Fe/H] and [Mg/Fe] alone give an excess of \gaComp\%, with upper limits of at most \gaCompHi\% in all variants. Adding the age gives factors of
\gaAge{} for models with and without colour (lower limits from \gaAgeLo). Taken at face value, shared age and composition can therefore explain the whole
excess. The estimate for age is not reliable, however. The age term hardly correlates between the two stars of a pair (\gaRage). This is expected
if the light of an unresolved companion changes the age derived for the star itself. The correction for measurement errors then
makes the effect too large. For stars brighter than $M_G = 4.5$, whose ages are better determined, the variance due to age falls from \gaVage{} to at most \gaVbright. Better ages of wide-pair members are
needed to decide this.

\end{appendix}

\end{document}